\pdfoutput=1
\documentclass[letterpaper,11pt]{article}
\usepackage[T1]{fontenc}
\usepackage{lmodern}
\usepackage[margin=.88in,headheight=14pt,headsep=17pt]{geometry}
\usepackage{amsmath,amssymb,bm,graphicx,booktabs,needspace,fancyhdr}
\usepackage{microtype,xcolor}
\usepackage[numbers,sort&compress]{natbib}
\usepackage{caption}
\usepackage{placeins}
\definecolor{refblue}{HTML}{174E88}
\usepackage[colorlinks=true,allcolors=refblue,pdfencoding=auto,psdextra,
 pdftitle={When crowding speeds up network recovery},
 pdfauthor={Callie Reid and Malbor Asllani},bookmarksnumbered=true]{hyperref}
\usepackage{bookmark}
\newcommand{\Lsym}{\mathcal L_{\rm sym}}
\newcommand{\Jsym}{J_{\rm sym}}

\newcommand{\diag}{\operatorname{diag}}

\newcounter{appendixpart}
\renewcommand{\theappendixpart}{\Roman{appendixpart}}
\newcommand{\papersection}[1]{\Needspace{4\baselineskip}\subsection*{#1}\addcontentsline{toc}{section}{#1}}
\newcommand{\appendixheading}[2]{\Needspace{6\baselineskip}\refstepcounter{appendixpart}\label{#1}%
\subsection*{\theappendixpart.\enspace #2}\addcontentsline{toc}{subsection}{\theappendixpart. #2}}
\begin{document}
\setlength{\abovedisplayskip}{8pt plus 2pt minus 3pt}
\setlength{\belowdisplayskip}{8pt plus 2pt minus 3pt}
\setlength{\abovedisplayshortskip}{3pt plus 2pt}
\setlength{\belowdisplayshortskip}{5pt plus 2pt minus 2pt}
\thispagestyle{plain}
\pdfbookmark[0]{When crowding speeds up network recovery}{titlepage}
\begin{center}
{\fontsize{19}{23}\selectfont\bfseries When crowding speeds up network recovery\par}
\vspace{8pt}
{\large Callie Reid and Malbor Asllani\par}
\vspace{3pt}
{\small\itshape Department of Mathematics, Florida State University, 1017 Academic Way, Tallahassee, Florida 32306, USA\par}
\end{center}
\vspace{4pt}
\begin{center}
\begin{minipage}{.93\textwidth}
\small
\centerline{\normalsize\bfseries Abstract}
\vspace{5pt}
\noindent
Crowding can shorten the time a system takes to halve its distance from equilibrium while slowing its final approach. We study diffusion of a single conserved species on networks of finite-capacity sites. Starting from equilibrium, we add a small amount of mass at a single site. At the new equilibrium, each site holds a share of the added mass. Crowding can localize the fastest relaxation mode at the release site. Using the \emph{localization reduction}, we estimate its decay rate and, when this mode dominates the local response, the time needed for the source to release half the mass it must redistribute. Whether rapid release accelerates collective recovery depends on where the mass goes. If neighboring sites receive more than their equilibrium shares, the additional mass must be redistributed again. By following this redistribution through at most three jumps, we derive a sufficient condition for a shorter recovery half-time than any dilute release can achieve. In 103 of 196 empirical networks, half occupancy reduces the minimum half-time by more than \(5\%\) relative to the dilute limit. In 95 of these, reaching \(99.9\%\) recovery takes more than \(5\%\) longer when the release site is held fixed at the half-occupancy optimum.
\end{minipage}
\end{center}
\papersection{Introduction}
Does diffusion speed up or slow down as particle density increases? In supported lipid bilayers, individual lipopolymers diffuse more slowly at higher concentrations~\cite{zhangself}, yet an imposed concentration gradient relaxes faster~\cite{zhang}. For hard spheres, volume exclusion alone can produce this contrast~\cite{bruna2012}. In suspensions of eye-lens proteins, light scattering reveals a fast collective mode as the concentration rises~\cite{eye}. Near equilibrium, the same laws govern the relaxation of weak imposed gradients and spontaneous concentration fluctuations~\cite{onsager1931}. We show that crowding can speed up early recovery while slowing the final approach to equilibrium.

Two regions connected by a narrow passage can each reach local equilibrium long before they equilibrate with one another. In cardiac muscle cells, for example, mitochondria restrict the paths available to diffusing macromolecules. Wilson \emph{et al.}~\cite{wilson2021} represented this geometry as a network of reservoirs with crowding confined to the connecting channels. Crowding can also occur at the nodes themselves. In models of communication networks, for instance, a congested router can reject incoming packets~\cite{demoura2005,demartino2009congestion}. In food webs, top predators link energy channels with different turnover rates~\cite{rooney2006}. In ecological models, abundant species can govern early recovery after a pulse, while rare species dominate later~\cite{arnoldi2018}.

We study diffusion of a single conserved species on a network of finite-capacity sites~\mbox{\cite{PhysRevLett.120.158301,carletti2020nonlinear}}. Related walks have been used to infer degree distributions in multigraphs~\cite{dekemmeter2024multi}, model epidemics~\cite{siebert2022nonlinear} and explain spatial segregation~\cite{de2022self,de2024emergence,orgeron2025habitat}. We model \emph{volume exclusion}~\cite{liggett1999stochastic,fanelli2010diffusion} through a partial exclusion process~\cite{schutz1994,giardina2009}. A particle chooses an edge in proportion to its weight and can move only into a vacant slot. Along a shared edge, the attempt rate per particle is higher at the site of smaller strength (total incident weight). Exclusion thus affects the opposing currents unequally~\cite{PhysRevLett.120.158301,galanti2016}.

Starting from equilibrium, we add a small pulse at one site, the source. At the new equilibrium, each site holds a share of the pulse. A site has a \emph{surplus} if it holds more than its new equilibrium mass and a \emph{deficit} if it holds less. Initially, only the source has a surplus. It equals the combined deficits elsewhere. The pulse leaves less room for arrivals at the source. If crowding suppresses arrivals more than departures, the source initially sheds its surplus faster than in the dilute limit. Filling a neighbor's deficit reduces the total surplus. Further transfers merely shift surplus to that neighbor.

The recovery half-time measures how long it takes the sum of all surpluses to halve. The slowest excited mode controls the final approach to equilibrium, yet a fast mode localized at the source~\cite{mcgraw2008,hata2017,pastor2016} can carry most of the initial surplus. We use the \emph{localization reduction}~\cite{qian2026complexity} to estimate how fast this mode decays. Tracking the pulse through at most three jumps gives a sufficient condition for a shorter half-time than the dilute optimum. We test these predictions on 196 empirical networks.

\begin{figure}[!t]\centering
\includegraphics[width=.97\textwidth]{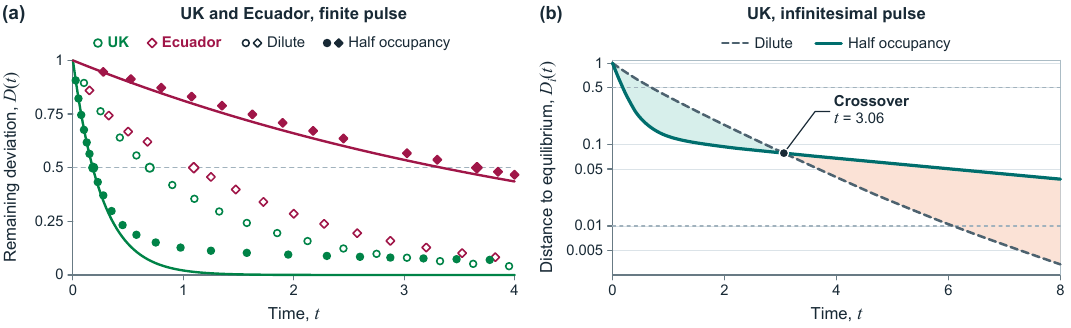}
\caption{Recovery on the 1910 currency network. (a) Symbols show nonlinear simulations of the normalized network distance from equilibrium for pulses of \(5\%\) of site capacity at zero (open) and half occupancy (filled). Lines estimate the normalized source surplus at half occupancy, \(e^{-d_i t}\). The UK network half-time is then \(72.2\%\) shorter than the best dilute half-time of \(0.662\). (b) For an infinitesimal UK pulse, the curves cross at \(t\simeq3.06\).}
\label{fig:pulsecurves}
\end{figure}

\papersection{Transport and recovery}
\begingroup
\setlength{\parskip}{1pt}
\setlength{\abovedisplayskip}{5pt plus 2pt minus 1pt}
\setlength{\belowdisplayskip}{5pt plus 2pt minus 1pt}
\setlength{\belowdisplayshortskip}{4pt plus 1pt minus 1pt}
Let \(W\) be a symmetric nonnegative matrix of edge weights on a connected \(n\)-site network with \(W_{ii}=0\) and strengths \(k_i=\sum_j W_{ij}\). Give each site \(\Omega\) slots. In the node-centric walk, each particle attempts a move at unit rate~\cite{masuda2017random}. From \(i\) it chooses \(j\) with probability \(W_{ij}/k_i\) and samples one slot at \(j\) uniformly. It moves only if that slot is empty. For \(\Omega=1\) this is simple exclusion on a graph~\cite{biswal2023}. Given \(N_j\) particles at the chosen site \(j\), the success probability is \(1-N_j/\Omega\).

As \(\Omega\to\infty\) on a fixed network, the fractions \(N_i/\Omega\) converge to deterministic densities \(x_i\)~\cite{kurtz1970}. They obey \(\dot x_i=\sum_j W_{ij}[x_j(1-x_i)/k_j-x_i(1-x_j)/k_i]\)~\mbox{\cite{PhysRevLett.120.158301,carletti2020nonlinear}}. With the random-walk Laplacian \(\mathcal L_{ij}=W_{ij}/k_j-\delta_{ij}\), this becomes
\begin{equation}
\dot x_i=\sum_j\mathcal L_{ij}
\left[1-\left(1-\frac{k_j}{k_i}\right)x_i\right]x_j .
\label{eq:walk}
\end{equation}
On regular networks, where all sites have equal strength, the nonlinear term vanishes identically, irrespective of occupancy~\cite{Note1}. The dilute law \({x_i^*\propto k_i}\) gives way to the saturating profile \({x_i^*=ak_i/(1+ak_i)}\)~\mbox{\cite{PhysRevLett.120.158301,carletti2020nonlinear}}, with \(a\) fixed uniquely by the conserved mass \(M\).

We start at equilibrium with mean occupancy \(\rho=M/n\). At \(t=0\) we add mass \(\varepsilon\) at site \(i\). By mass conservation, the mass that some sites hold above their new equilibrium values is precisely what other sites lack. Summing absolute deviations counts this mass twice. We define \(D_i(t)\) as the fraction of the initial surplus remaining across all sites at time \(t\). Taking the large-capacity limit before the small-pulse limit gives
\begin{equation}
T_i(\rho)=\inf\bigl\{t\geq 0: D_i(t)\leq \tfrac{1}{2}\bigr\},\qquad \text{where}\quad D_i(t)=\lim_{\varepsilon\downarrow0}
\frac{\sum_j|x_j(t)-x_j^*(M+\varepsilon)|}
     {\sum_j|x_j(0^+)-x_j^*(M+\varepsilon)|}.
\label{eq:halftime}
\end{equation}

In Fig.~\ref{fig:pulsecurves}(a) we add \(0.05\) of a site's capacity on the 1910 currency network~\cite{flandreauJobst}. From zero to half occupancy the UK half-time falls from \(0.696\) to \(0.184\), while Ecuador's rises from \(1.095\) to \(3.659\). For an infinitesimal UK pulse, the normalized distance to equilibrium \(D_i(t)\) is smaller at half occupancy than in the dilute limit until \(t\simeq3.06\) and larger thereafter [Fig.~\ref{fig:pulsecurves}(b)].\par
\endgroup

\begin{figure}[!t]\centering
\includegraphics[width=\textwidth]{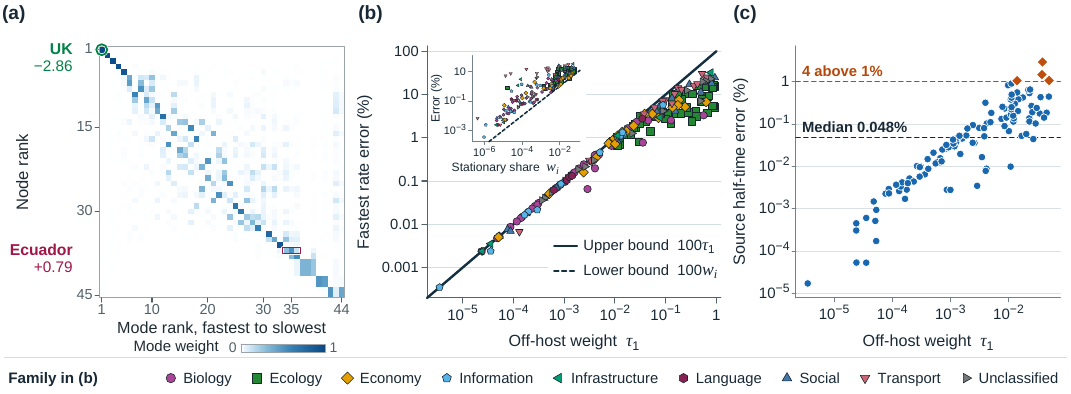}
\caption{Localization at half occupancy. (a) Squared components \(|v_i^{(m)}|^2\) of nonstationary modes on the currency network. Rows follow decreasing \(d_i=1-s_i\), columns decreasing decay rate. Labels give \(s_i\) and outlines mark dominant modes. Columns 37 and 38 each show half the diagonal of their common eigenspace projector. (b) Relative error \(E_1\) in the fastest decay rate and its bounds [Eq.~\eqref{eq:fast}] for 196 networks. (c) Absolute relative error in the predicted source half-time [Eq.~\eqref{eq:localpulse}] for the 111 strongly localized networks.}
\label{fig:localization}
\end{figure}

\papersection{What determines the release rate?}
To find the initial release rate, we linearize about the original equilibrium. Write Eq.~\eqref{eq:walk} as \(\dot{\bm x}=\mathcal L\bm x+\bm N(\bm x)\), where \(\bm N(\bm x)=\diag(x_i)(\mathcal L^{\mathsf T}-\mathcal L)\bm x\). The product rule gives the Jacobian at equilibrium,
\begin{equation}
\begin{aligned}
J&=\mathcal L+D\bm N(\bm x^*)=\mathcal L+\diag(x_i^*)(\mathcal L^{\mathsf T}-\mathcal L)+\diag(\bm s),
\end{aligned}
\label{eq:s}
\end{equation}
where \(\bm s=(\mathcal L^{\mathsf T}-\mathcal L)\bm x^*\). On regular networks, all shifts vanish. Let \(K=\diag(k_i)\) and \(R=I+aK\). The equilibrium profile gives \(I-\diag(x_i^*)=R^{-1}\). Using \(K\mathcal L^{\mathsf T}=\mathcal L K\), we obtain \(RJR^{-1}=\mathcal L+\diag(\bm s)\). The usual random-walk symmetrization then yields
\begin{equation}
\Jsym=C^{1/2}JC^{-1/2}
=\Lsym+\diag(\bm s),
\label{eq:sym}
\end{equation}
where \(C^{1/2}=K^{-1/2}R\), \(c_i=C_{ii}\), and \(\Lsym=K^{-1/2}WK^{-1/2}-I\).

Symmetrization preserves decay rates and gives orthogonal modes. Crowding changes only the diagonal, \((\Jsym)_{ii}=J_{ii}=-1+s_i\equiv-d_i\). Since the pulse changes only \(x_i\), the source initially loses mass at rate \(\varepsilon d_i\). If \(x_i^*\) exceeds the weighted mean occupancy of its neighbors, \(\sum_j W_{ij}x_j^*/k_i\), then \(s_i<0\) and \(d_i>1\). Release starts faster than in the dilute limit (UK). Below this mean, \(s_i>0\) and \(d_i<1\), so release starts more slowly (Ecuador) [Fig.~\ref{fig:localization}(a)]. Equal-strength sites can have opposite shifts if their neighbors differ in strength. As diagonal entries separate, a mode can concentrate on one site. The localization reduction~\cite{qian2026complexity} then approximates its eigenvalue by that site's diagonal entry. At occupancy \(\rho\), choose an orthonormal eigenbasis
\begin{equation}
\Jsym v^{(m)}=\mu_m v^{(m)},\qquad
\mu_1\leq\cdots\leq\mu_{n-1}<\mu_n=0 .
\label{eq:jmodes}
\end{equation}
Nonstationary modes decay at rates \(|\mu_m|\), from fastest (\(m=1\)) to slowest (\(m=n-1\)). The host \(\eta_m\) maximizes \(|v_i^{(m)}|^2\) [Fig.~\ref{fig:localization}(a)]. The tail weight is \(\tau_m=1-|v_{\eta_m}^{(m)}|^2\).

Can we predict where the fastest mode localizes without computing its eigenvector? Localization at the site with the largest \(d_i\) is favored when the gaps \(d_i-d_j\) are large relative to the couplings (\hyperref[sec:host]{Appendix,~Sec.~I}). At half occupancy, 111 of the 196 networks have a nondegenerate fastest mode with more than \(95\%\) of its weight on one site. In 107 of these cases, Eq.~\eqref{eq:apphost} guarantees this concentration at the predicted site.

Reading the host row of Eq.~\eqref{eq:jmodes} with \(\eta=\eta_m\) gives
\begin{equation}
\mu_m=-d_\eta+
\sum_{j\ne\eta}\frac{W_{\eta j}}{\sqrt{k_\eta k_j}}
\frac{v_j^{(m)}}{v_\eta^{(m)}} .
\label{eq:row}
\end{equation}

For a mode concentrated at \(\eta\), the small off-host amplitudes suppress the last term, giving
\begin{equation}
\widehat\mu_m^{\,\rm host}=-d_{\eta_m}=-1+s_{\eta_m}.
\label{eq:reduction}
\end{equation}

\papersection{The fastest decay rate}
We estimate \(|\mu_1|\) by \(\max_i d_i\) without first locating the fastest mode. At the new equilibrium, site \(i\) holds a fraction \(w_i=dx_i^*/dM\) of an infinitesimal pulse. This equals the stationary mode's weight \(|v_i^{(n)}|^2\) at \(i\) (\hyperref[sec:pulse]{Appendix,~Sec.~II}). For every site, Eq.~\eqref{eq:jmodes} and orthonormality give
\begin{align*}
 |\mu_1||v_i^{(1)}|^2\leq d_i=\sum_{m<n}|\mu_m||v_i^{(m)}|^2\leq|\mu_1|(1-w_i).
\end{align*}
For \(i\in\arg\max_j d_j\), set \(\widehat\mu_1=-d_i\). The lower bound at \(\eta_1\) and the upper bound at \(i\) give
\begin{equation}
 w_i\leq E_1\equiv\frac{\widehat\mu_1-\mu_1}{|\mu_1|}\leq\tau_1.
\label{eq:fast}
\end{equation}
Figure~\ref{fig:localization}(b) plots \(E_1\) at half occupancy against the off-host weight \(\tau_1\) and, in the inset, the stationary share \(w_i\). In 138 of 196 empirical networks, the error is below \(5\%\). For the UK, \(d_i=3.864\) and \(|\mu_1|=3.917\), giving an error of \(1.36\%\) against an upper bound of \(1.40\%\). From the dilute limit to half occupancy, the fastest mode becomes more localized in 187 networks and the median relative error falls from \(46.5\%\) to \(1.74\%\).

The estimate uses only the network and equilibrium. Its accuracy depends on the fastest mode, whose host may differ from the site maximizing \(d_i\). For a repeated fastest eigenvalue we take \(\tau_1=1-\max_i(P_1)_{ii}\), where \(P_1\) projects onto its eigenspace.

\papersection{Linear response and localization}
For an infinitesimal pulse released at \(i\), let \(p_j(t)\) be the fraction at site \(j\). The deviation from the new equilibrium per unit pulse mass is \(\delta_j(t)=p_j(t)-w_j\). \hyperref[sec:pulse]{Section~II of the Appendix} gives
\begin{equation}
\delta_j(t)=\sqrt{\frac{c_i}{c_j}}\sum_{m=1}^{n-1}
 e^{\mu_m t}v_i^{(m)}v_j^{(m)} .
\label{eq:pulse}
\end{equation}
Superposition gives the response to any small redistribution. Since \(p_i(0^+)=1\), the initial source surplus and the combined deficits elsewhere both equal \(1-w_i\). Setting \(j=i\) and \(t=0^+\) in Eq.~\eqref{eq:pulse} gives
\begin{equation*}
\|\bm\delta(0^+)\|_1=2(1-w_i)=2\sum_{m<n}|v_i^{(m)}|^2.
\end{equation*}
At \(i=\eta_m\), term \(m\) equals \(1-\tau_m\). Hence
\begin{equation}
2(1-\tau_m)\leq \|\bm\delta(0^+)\|_1\leq2.
\label{eq:initialdistance}
\end{equation}
At equilibrium, the host retains at most a fraction \(\tau_m\) of the pulse, regardless of the mode's decay rate. For \(m=1\), Eq.~\eqref{eq:fast} extends this bound to every maximizer of \(d_i\).

Mass leaving the source can fill a deficit or create a surplus elsewhere. Since surpluses balance deficits, Eqs.~\eqref{eq:halftime} and~\eqref{eq:pulse} give, with \([z]_+=\max(z,0)\),
\begin{equation*}
D_i(t)=\underbrace{\sum_{m<n}\frac{|v_i^{(m)}|^2}{1-w_i}e^{\mu_m t}}_{\delta_i(t)/(1-w_i)\ \text{(source)}}
+\underbrace{\frac{\sum_{j\ne i}[\delta_j(t)]_+}{1-w_i}}_{R_i(t)\ \text{(elsewhere)}}.
\end{equation*}

Let \(T_i^{\rm src}\) be the time for the source surplus to halve. At that instant,
\[
D_i(T_i^{\rm src})=\tfrac12+R_i(T_i^{\rm src}).
\]
Thus \(T_i\geq T_i^{\rm src}\), with equality precisely when no other site exceeds its new equilibrium occupancy. If modes with decay rates close to \(d_i\) carry most of the initial source surplus, the normalized source surplus decays approximately as \(e^{-d_i t}\). Setting this exponential to \(1/2\) gives
\begin{equation}
T_i^{\rm src}\simeq T_i^{\rm loc}\equiv\frac{\ln2}{d_i}.
\label{eq:localpulse}
\end{equation}
Choosing \(i_{\rm loc}\in\arg\max_i d_i\) minimizes the estimated source half-time. In all 111 strongly localized networks, this site hosts the fastest mode. Releasing the pulse elsewhere can shorten the network half-time.

At half occupancy, the fastest mode carries \(99.7\%\) of the initial UK surplus. In Ecuador, three modes with rates near \(d_i\) carry \(92.7\%\) [Fig.~\ref{fig:localization}(a)]. In both cases, less than \(5\%\) of the remaining surplus lies outside the source at the network half-time. This explains why Eq.~\eqref{eq:localpulse} also approximates \(T_i\) [Fig.~\ref{fig:pulsecurves}(a)]. By the crossover in Fig.~\ref{fig:pulsecurves}(b), \(98.3\%\) of the remaining UK surplus lies outside the source. The full linear response reproduces all four nonlinear half-times within \(0.41\%\).

\begin{figure}[!t]\centering
\includegraphics[width=\textwidth]{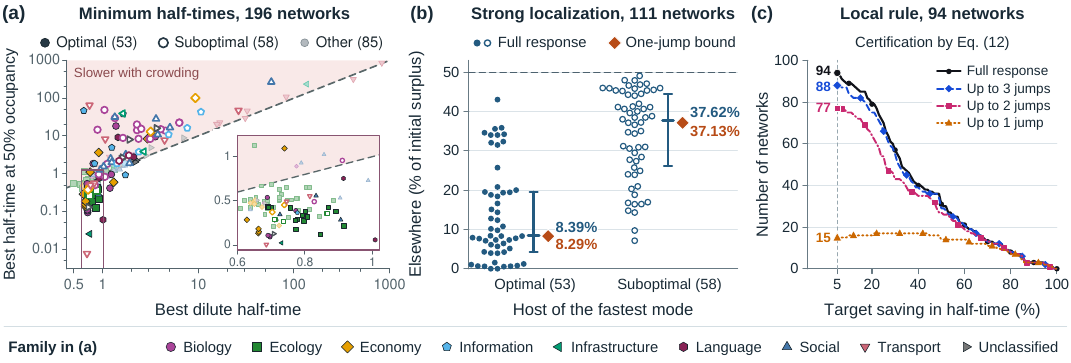}
\caption{Collective recovery after an infinitesimal pulse. (a) Minimum half-times over release sites for 196 networks. Crowding slows recovery above the diagonal. For a simple fastest mode with \(\tau_1<0.05\) at half occupancy, filled and open symbols denote optimal and suboptimal hosts, respectively. Other networks are faded. The inset uses linear axes. (b) Fraction of the initial surplus outside the host at \(T_i^{\rm loc}\) for the 111 highlighted networks. Circles show networks, bars the median and interquartile range, and diamonds the median one-jump lower bound. The dashed line marks half the initial surplus. (c) The solid curve counts networks exceeding each target saving at \(i_{\rm loc}\) relative to the dilute optimum (94 at \(5\%\)). Other curves count gains certified by Eq.~\eqref{eq:test} with up to one, two or three jumps.}
\label{fig:collective}
\end{figure}

\papersection{From local release to collective recovery}
For releases at the fastest mode's host in the 111 strongly localized networks, Eq.~\eqref{eq:localpulse} gives median absolute relative errors of \(0.048\%\) for the source half-time [Fig.~\ref{fig:localization}(c)] and \(98.1\%\) for the network half-time. What distinguishes the 53 hosts that minimize the network half-time from the other 58 [Fig.~\ref{fig:collective}(a)]?

At \(T_i^{\rm loc}\), suboptimal hosts typically leave more surplus elsewhere [Fig.~\ref{fig:collective}(b)]. Once a neighbor's deficit is filled, further arrivals merely shift the surplus. Another jump can carry it to sites still in deficit.

How much mass must still be redistributed? Summing the deficits gives~\cite{lpw}
\[
(1-w_i)D_i(t)=\sum_j[w_j-p_j(t)]_+=1-\sum_j\min\{w_j,p_j(t)\}.
\]
The sum of minima counts pulse mass up to each site's equilibrium share. Initially, only the source contributes \(w_i\). Filling half the initial deficit raises the sum to \(w_i+(1-w_i)/2=(1+w_i)/2\). A jump carries the perturbation across one edge. Counting only paths of at most three jumps gives a lower bound \(\ell_j(t)\) on \(p_j(t)\) [Eq.~\eqref{eq:apppaths}]. Thus, regardless of localization,
\begin{equation}
\sum_j\min\{w_j,\ell_j(t)\}>\frac{1+w_i}{2}
\quad\Longrightarrow\quad T_i<t.
\label{eq:test}
\end{equation}

If the test fails, longer paths may still fill enough deficits. For any source, satisfying Eq.~\eqref{eq:test} at \(t=0.95\min_k T_k(0)\) guarantees a saving above \(5\%\) over the dilute optimum. For the UK, two jumps guarantee a saving above \(70\%\) (\hyperref[sec:recovery]{Appendix,~Sec.~III}).

\papersection{Recovery on empirical networks}
We remove loops from each recorded matrix \(A\)~\cite{avena2018communication,mihalcea2004textrank,Kunegis2016,TransportationNetworks,Dunne2013,Eklof2013} and retain the largest connected component of \(W=(A+A^{\mathsf T})/2\). Of 229 networks, 196 have at most 10,000 sites in this component. We optimize the release site separately at each occupancy [Fig.~\ref{fig:collective}(a)]. Relative to the dilute optimum, the minimum half-time at half occupancy falls by over \(5\%\) in 103 networks and rises by over \(5\%\) in 83. The fastest mode can be strongly localized in either group. Gains above \(5\%\) occur in 54 of 60 ecological networks and 49 of 136 others. The median change is an \(11.1\%\) decrease overall and a \(26.6\%\) increase outside ecology.

At \(i_{\rm loc}\), 94 of the 103 gains persist. In 41 of these networks, half recovery requires redistribution beyond the source's neighbors [Eq.~\eqref{eq:appreach}]. At the \(5\%\) target in Fig.~\ref{fig:collective}(c), Eq.~\eqref{eq:test} certifies 15, 77 and 88 of the 94 gains with up to one, two and three jumps, respectively.

In the 103 networks with gains, we fix the release site at the half-occupancy optimum. The pulse excites the slowest mode at both densities, and crowding slows its decay. The recovery curves must therefore cross. In 95 networks, including 49 of 53 food webs and all six commodity trade networks, \(99.9\%\) recovery takes over \(5\%\) longer.

At this fixed site, using the dilute initial deviation at both densities preserves 91 of the 103 gains over the dilute optimum. In separate nonlinear tests with pulses of \(1\%\) of site capacity, 100 gains persist, one at a different site.

\Needspace{10\baselineskip}
\papersection{Discussion}
Why do the curves in Fig.~\ref{fig:pulsecurves}(b) cross? At half occupancy, the fastest mode is localized at the UK source and carries nearly all its initial surplus. The source sheds its surplus rapidly, and most of the released mass fills deficits elsewhere. This shortens the network half-time. The slowest mode carries only \(0.15\%\) of the initial source surplus, yet it dominates at late times. Its decay time rises from \(2.85\) in the dilute limit to \(7.80\) at half occupancy.

A similar crossover appears in the light-scattering data of Hattori \emph{et al.}~\cite{hattori}. Comparing their fits [Figs.~4(b) and 4(d)], we find that the autocorrelation halves sooner in the more concentrated microemulsion but decays more slowly at late times. The fast mode now accounts for more than half the decay (\(59\%\) versus \(27\%\)). The authors attribute the fast mode to collective diffusion and the slow mode to fluctuations in droplet size or composition. In our model, crowding can produce the same crossover for a single conserved species.

Could the evolution of feeding interactions help explain why crowding so often shortens the half-time but delays near-complete recovery on food webs?

\Needspace{6\baselineskip}
\smallskip\noindent\textbf{Acknowledgments.}\enspace The authors acknowledge support from the FSU CRC-SEED program, \emph{Structure and Dynamics of Non-Normal~Networks}. The authors conceived the study and interpreted the results. ChatGPT \mbox{(6.3 Astra)} was used to assist with selected proofs and software development.

\smallskip\noindent\textbf{Data availability.}\enspace The authors' archive contains the network matrices, per-network results, and numerical scripts.
\par
\FloatBarrier
\begingroup
\renewcommand{\bibsection}{\papersection{References}}
%
\endgroup

\clearpage
\fancyhead[R]{\small Appendix}
\appendix
\section*{Appendix}\addcontentsline{toc}{section}{Appendix}
\setcounter{equation}{0}
\renewcommand{\theequation}{A\arabic{equation}}
\renewcommand{\theHequation}{appendix.\arabic{equation}}
\appendixheading{sec:host}{Localization of the fastest relaxation mode}
At equilibrium, \(x_j^*/k_j=a(1-x_j^*)\). Substituting into Eq.~\eqref{eq:s} gives
\[
 d_i=1-s_i=\frac{\sum_j W_{ij}(1-x_j^*)}{k_i(1-x_i^*)}.
\]
We wish to determine whether the fastest relaxation mode localizes at the site \(i=i_{\rm loc}\) with the largest local decay rate \(d_i\). Separating this site from the remaining network, we write
\[
 \Jsym=\begin{pmatrix}-d_i&u^{\mathsf T}\\ u&H\end{pmatrix},
 \qquad v^{(1)}=\begin{pmatrix}\alpha\\z\end{pmatrix},
\]
where \(u_j=W_{ji}/\sqrt{k_jk_i}\) and \(H\) is the principal submatrix obtained by removing site \(i\). Strong localization at \(i\) means that \(|\alpha|^2\simeq1\) and consequently \(\|z\|_2^2\simeq0\). Our objective is to bound the latter quantity without computing the eigenvector.

Since \(\Jsym\) is symmetric, evaluating the Rayleigh quotient at the canonical unit vector \(e_i\) gives
\[
 \mu_1=\min_{\|x\|_2=1}x^{\mathsf T}\Jsym x
 \leq e_i^{\mathsf T}\Jsym e_i=-d_i.
\]
We may therefore write \(\mu_1=-d_i-\varepsilon_i\), with \(\varepsilon_i\geq0\). The eigenvalue equation at any site \(j\ne i\) becomes
\[
 (d_i-d_j+\varepsilon_i)z_j
 =-u_j\alpha-\sum_{k\ne i,j}H_{jk}z_k.
\]
This expression reveals how differences in local decay rates compete with the couplings between sites. For \(\alpha\ne0\) and \(d_i>d_j\) for all \(j\ne i\), neglecting \(\varepsilon_i\) and retaining only the direct coupling to \(i\) gives
\[
 \frac{z_j}{\alpha}\simeq
 -\frac{W_{ji}}{\sqrt{k_jk_i}(d_i-d_j)}.
\]
Using the normalization of the eigenvector, we obtain
\[
 |v_i^{(1)}|^2\simeq
 \left[1+\sum_{j\ne i}
 \frac{W_{ij}^2}{k_i k_j(d_i-d_j)^2}\right]^{-1}.
\]
Thus, large differences in local decay rates relative to the couplings favor localization. In the dilute limit, all \(d_i=1\), and this mechanism for localization disappears.

We now establish a rigorous bound retaining all couplings. Introducing \(M_i=H+d_iI\), the lower block of the eigenvalue equation reads
\[
 (M_i+\varepsilon_i I)z=-\alpha u.
\]
Suppose that \(M_i\) is positive definite, equivalently that \(-d_i<\lambda_{\min}(H)\). Its diagonal entries \(d_i-d_j\) must then be positive, so \(d_i\) is the unique maximum. Since \(\varepsilon_i\geq0\), the matrix \(M_i+\varepsilon_i I\) is invertible and
\[
 z=-\alpha(M_i+\varepsilon_i I)^{-1}u.
\]
Every component of the eigenvector is therefore uniquely determined by the single amplitude \(\alpha\). Moreover, \(\alpha=0\) would imply \(z=0\), contradicting normalization. The eigenspace is consequently one-dimensional and, since \(\Jsym\) is symmetric, \(\mu_1\) is simple.

Let \(y\) solve \(M_i y=u\), and let \(\nu_r>0\) and \(q_r\) denote the eigenvalues and orthonormal eigenvectors of \(M_i\). Expanding \(u\) in this basis gives
\begin{align*}
 \|z\|_2^2&=|\alpha|^2\sum_r\frac{|q_r^{\mathsf T}u|^2}{(\nu_r+\varepsilon_i)^2}\\
 &\leq|\alpha|^2\sum_r\frac{|q_r^{\mathsf T}u|^2}{\nu_r^2}\\
 &=|\alpha|^2\|y\|_2^2.
\end{align*}
Using \(1=|\alpha|^2+\|z\|_2^2\) and writing the equations for \(y\) componentwise, we obtain
\begin{equation}
 \begin{aligned}
 |v_i^{(1)}|^2&\geq\frac{1}{1+\displaystyle\sum_{j\ne i}y_j^2},\\[6pt]
 y_j&=\frac{\displaystyle u_j-\sum_{k\ne i,j}H_{jk}y_k}{d_i-d_j}.
 \end{aligned}
 \label{eq:apphost}
\end{equation}
The differences \(d_i-d_j\) that govern the direct-coupling approximation thus reappear in the rigorous bound. The additional sum accounts for indirect interactions through the remaining network, allowing even sites that are not neighbors of \(i\) to contribute. Hence \(\sum_{j\ne i}y_j^2<1\) guarantees that \(i\) is the unique host, while \(\sum_{j\ne i}y_j^2<1/19\) guarantees that more than \(95\%\) of the eigenvector weight concentrates at \(i\).

\medskip
\appendixheading{sec:pulse}{Linear response to a single-site pulse}
Let \(p_j(t)=(e^{tJ})_{ji}\). Following a pulse of mass \(\varepsilon\) at \(i\), linearization about the original equilibrium gives
\[
 x_j(t)-x_j^*(M+\varepsilon)=\varepsilon[p_j(t)-w_j]+O(\varepsilon^2).
\]
Thus \(\delta_j(t)=p_j(t)-w_j\). Since \(dx_j^*/da=c_j^{-1}\),
\[
 w_j=\frac{dx_j^*}{dM}=\frac{c_j^{-1}}{\sum_\ell c_\ell^{-1}} .
\]
Differentiating the stationarity condition gives \(J\bm w=0\). Hence \(C^{1/2}\bm w\), after normalization, gives \(v_j^{(n)}=\sqrt{w_j}\). By Eq.~\eqref{eq:sym},
\[
 (e^{tJ})_{ji}=\sqrt{\frac{c_i}{c_j}}\sum_{m=1}^n
 e^{\mu_m t}v_i^{(m)}v_j^{(m)} .
\]
The stationary term is \(\sqrt{c_i/c_j}\sqrt{w_iw_j}=w_j\). Subtracting it leaves Eq.~\eqref{eq:pulse}.

The off-diagonal entries of \(J\) are nonnegative and its columns sum to zero~\cite{szederkenyi}. Connectivity makes \(e^{tJ}\) strictly positive for \(t>0\). Its columns sum to one, so Perron--Frobenius and Eq.~\eqref{eq:sym} give Eq.~\eqref{eq:jmodes}. Each row mixes both signs of any nonzero deviation of zero total mass. Hence its one-norm decreases strictly and \(D_i(t)\to0\). These jump rates describe the spread of the excess. The rates for a tagged particle generally differ.

\medskip
\appendixheading{sec:recovery}{Analytical guarantee of accelerated recovery}
To establish when crowding accelerates recovery, we bound the crowded half-time from above and the optimal dilute half-time from below.

We first count the mass redistributed along paths of at most three jumps~\cite{bone}. For \(0<\rho<1\), let \(\gamma_{jk}=J_{jk}=W_{jk}(1+ak_k)/[k_k(1+ak_j)]\) for \(j\ne k\), \(\gamma_{kk}=0\), and \(d_k=\sum_j\gamma_{jk}\).

Let \(p_j^{(r)}(t)\) denote the fraction of the pulse that has made exactly \(r\) jumps and is at site \(j\) at time \(t\). The fraction that has never left the source is \(p_j^{(0)}(t)=\delta_{ji}e^{-d_i t}\). Conditioning on the last jump, from \(k\) to \(j\) at time \(s\), gives
\[
p_j^{(r)}(t)=\sum_k\gamma_{jk}\int_0^t e^{-d_j(t-s)}p_k^{(r-1)}(s)\,ds.
\]
The exponential accounts for the fraction that remains at \(j\) after arrival. The recursion includes returns to previously visited sites. Since every omitted path contributes nonnegative mass, retaining at most three jumps gives
\begin{equation}
\ell_j(t)\equiv\sum_{r=0}^{3}p_j^{(r)}(t)\leq p_j(t).
\label{eq:apppaths}
\end{equation}
Substitution into the total variation identity preceding Eq.~\eqref{eq:test} gives
\[
(1-w_i)D_i(t)\leq 1-\sum_j\min\{w_j,\ell_j(t)\}.
\]
Requiring the right-hand side to fall below half the initial surplus, \((1-w_i)/2\), yields Eq.~\eqref{eq:test}.

To bound the dilute optimum, we use the return probability at the source. The normalized source surplus in Eq.~\eqref{eq:pulse} is a weighted sum of exponentials. By the spectral identity preceding Eq.~\eqref{eq:fast}, their mean decay rate is \(d_i/(1-w_i)\leq|\mu_1|\). Surplus elsewhere is nonnegative. Jensen's inequality gives the return bound~\cite{aldousfill},
\begin{equation}
D_i(t)\geq \frac{p_i(t)-w_i}{1-w_i}
       \geq \exp\!\left[-\frac{d_i}{1-w_i}\,t\right].
\label{eq:appjensen}
\end{equation}
Consequently,
\[
 \min_j T_j(\rho)\geq \frac{\ln 2}{|\mu_1|}
  =(1-E_1)T_{i_{\rm loc}}^{\rm loc}.
\]
This lower bound holds for every release site. It gives no upper bound on the half-time at \(i_{\rm loc}\). In the dilute limit \(d_i=1\) and \(w_i(0)=k_i/\sum_j k_j\), so Eq.~\eqref{eq:appjensen} gives
\begin{equation}
\min_i T_i(0)\ \geq\ B=(1-\max_i w_i(0))\ln 2 .
\label{eq:appdilute}
\end{equation}

For a target saving \(0\leq\delta<1\), Eq.~\eqref{eq:test} can be evaluated directly at \(t=(1-\delta)\min_jT_j(0)\), as in the empirical comparisons. An entirely analytical guarantee follows by setting \(t_\delta=(1-\delta)B\). If Eq.~\eqref{eq:test} holds at \(t_\delta\), continuity and Eq.~\eqref{eq:appdilute} give
\begin{equation}
 T_i(\rho)<t_\delta=(1-\delta)B\leq(1-\delta)\min_jT_j(0).
\label{eq:appgain}
\end{equation}

To quantify how the bounds tighten with each additional jump, let \(\ell_j^{(r)}(t)=\sum_{m=0}^r p_j^{(m)}(t)\) count paths of at most \(r\) jumps. The fraction of the pulse carried by longer paths is \(R=1-\sum_j\ell_j^{(r)}(t)\). Let \(U=\sum_j[\ell_j^{(r)}(t)-w_j]_+\) be the surplus already accounted for. Distributing the remaining mass can increase this surplus by at most \(R\). Since \((1-w_i)D_i(t)=\sum_j[p_j(t)-w_j]_+\), we obtain
\begin{equation}
 \frac{U}{1-w_i}\leq D_i(t)\leq\frac{U+R}{1-w_i}.
 \label{eq:appinterval}
\end{equation}
Each additional jump reduces the unaccounted mass and narrows the interval by incorporating redistribution along longer paths.

For the lower endpoint, retaining only \(p_j^{(0)}(t)\) and \(p_j^{(1)}(t)\) in Eq.~\eqref{eq:apppaths} gives
\[
 (1-w_i)D_i(t)\geq e^{-d_i t}-w_i+
 \sum_{j\ne i}[p_j^{(1)}(t)-w_j]_+ .
\]
The first time the right-hand side falls to \((1-w_i)/2\) gives a lower bound \(\underline{T}_i\) on \(T_i\). If the right-hand side exceeds \((1-w_i)/2\) at \(T_i^{\rm loc}\), then \(T_i>T_i^{\rm loc}\).

Since \(U+R=1-\sum_j\min\{\ell_j^{(r)}(t),w_j\}\), the upper endpoint falls below \(1/2\) precisely when the corresponding truncation satisfies Eq.~\eqref{eq:test}. For the UK at \(t=0.30B=0.18668\), successive truncations give
\[
\begin{aligned}
r=1:\quad&[0.4934,\,0.5209],\\
r=2:\quad&[0.4956,\,0.4980],\\
r=3:\quad&[0.4957,\,0.4959],
\end{aligned}
\]
rounded outward. The full response gives \(0.4957\). Two jumps already suffice to guarantee a saving above \(70\%\) over every dilute release.

The network structure limits what each truncation can certify. Paths of at most \(r\) jumps can reach only sites within \(r\) edges of the source. Even if each such site received its entire equilibrium share, Eq.~\eqref{eq:test} would still require
\begin{equation}
 \sum_{1\leq {\rm dist}(i,j)\leq r}w_j>\frac{1-w_i}{2}.
 \label{eq:appreach}
\end{equation}
Here \({\rm dist}(i,j)\) counts edges on a shortest path. At half recovery the filled deficit is \((1-w_i)/2\). If the neighbors' combined share falls short, at least the difference must be filled beyond them. Of the 94 networks exhibiting gains above \(5\%\) at \(i_{\rm loc}\), 41 have neighboring deficits totaling less than half the initial surplus. In these networks, half recovery necessarily involves redistribution beyond the immediate neighbors. At \(t=0.95\min_jT_j(0)\), the two-jump test certifies 27 of these gains and the three-jump test certifies 36. Overall, three jumps certify 88 of the 94 gains.

\begin{thebibliography}{42}%
\makeatletter
\providecommand \@ifxundefined [1]{%
 \@ifx{#1\undefined}
}%
\providecommand \@ifnum [1]{%
 \ifnum #1\expandafter \@firstoftwo
 \else \expandafter \@secondoftwo
 \fi
}%
\providecommand \@ifx [1]{%
 \ifx #1\expandafter \@firstoftwo
 \else \expandafter \@secondoftwo
 \fi
}%
\providecommand \natexlab [1]{#1}%
\providecommand \enquote  [1]{``#1''}%
\providecommand \bibnamefont  [1]{#1}%
\providecommand \bibfnamefont [1]{#1}%
\providecommand \citenamefont [1]{#1}%
\providecommand \href@noop [0]{\@secondoftwo}%
\providecommand \href [0]{\begingroup \@sanitize@url \@href}%
\providecommand \@href[1]{\@@startlink{#1}\@@href}%
\providecommand \@@href[1]{\endgroup#1\@@endlink}%
\providecommand \@sanitize@url [0]{\catcode `\\12\catcode `\$12\catcode
  `\&12\catcode `\#12\catcode `\^12\catcode `\_12\catcode `\%12\relax}%
\providecommand \@@startlink[1]{}%
\providecommand \@@endlink[0]{}%
\providecommand \url  [0]{\begingroup\@sanitize@url \@url }%
\providecommand \@url [1]{\endgroup\@href {#1}{\urlprefix }}%
\providecommand \urlprefix  [0]{URL }%
\providecommand \Eprint [0]{\href }%
\providecommand \doibase [0]{https://doi.org/}%
\providecommand \selectlanguage [0]{\@gobble}%
\providecommand \bibinfo  [0]{\@secondoftwo}%
\providecommand \bibfield  [0]{\@secondoftwo}%
\providecommand \translation [1]{[#1]}%
\providecommand \BibitemOpen [0]{}%
\providecommand \bibitemStop [0]{}%
\providecommand \bibitemNoStop [0]{.\EOS\space}%
\providecommand \EOS [0]{\spacefactor3000\relax}%
\providecommand \BibitemShut  [1]{\csname bibitem#1\endcsname}%
\let\auto@bib@innerbib\@empty
\bibitem [{\citenamefont {Zhang}\ and\ \citenamefont
  {Hill}(2011{\natexlab{a}})}]{zhangself}%
  \BibitemOpen
  \bibfield  {author} {\bibinfo {author} {\bibfnamefont {H.-Y.}\ \bibnamefont
  {Zhang}}\ and\ \bibinfo {author} {\bibfnamefont {R.~J.}\ \bibnamefont
  {Hill}},\ }\bibfield  {title} {\bibinfo {title} {Concentration dependence of
  lipopolymer self-diffusion in supported bilayer membranes},\ }\href
  {https://doi.org/10.1098/rsif.2010.0200} {\bibfield  {journal} {\bibinfo
  {journal} {J. R. Soc. Interface}\ }\textbf {\bibinfo {volume} {8}},\ \bibinfo
  {pages} {127} (\bibinfo {year} {2011}{\natexlab{a}})}\BibitemShut {NoStop}%
\bibitem [{\citenamefont {Zhang}\ and\ \citenamefont
  {Hill}(2011{\natexlab{b}})}]{zhang}%
  \BibitemOpen
  \bibfield  {author} {\bibinfo {author} {\bibfnamefont {H.-Y.}\ \bibnamefont
  {Zhang}}\ and\ \bibinfo {author} {\bibfnamefont {R.~J.}\ \bibnamefont
  {Hill}},\ }\bibfield  {title} {\bibinfo {title} {Lipopolymer gradient
  diffusion in supported bilayer membranes},\ }\href
  {https://doi.org/10.1098/rsif.2010.0352} {\bibfield  {journal} {\bibinfo
  {journal} {J. R. Soc. Interface}\ }\textbf {\bibinfo {volume} {8}},\ \bibinfo
  {pages} {312} (\bibinfo {year} {2011}{\natexlab{b}})}\BibitemShut {NoStop}%
\bibitem [{\citenamefont {Bruna}\ and\ \citenamefont
  {Chapman}(2012)}]{bruna2012}%
  \BibitemOpen
  \bibfield  {author} {\bibinfo {author} {\bibfnamefont {M.}~\bibnamefont
  {Bruna}}\ and\ \bibinfo {author} {\bibfnamefont {S.~J.}\ \bibnamefont
  {Chapman}},\ }\bibfield  {title} {\bibinfo {title} {Diffusion of multiple
  species with excluded-volume effects},\ }\href
  {https://doi.org/10.1063/1.4767058} {\bibfield  {journal} {\bibinfo
  {journal} {J. Chem. Phys.}\ }\textbf {\bibinfo {volume} {137}},\ \bibinfo
  {pages} {204116} (\bibinfo {year} {2012})}\BibitemShut {NoStop}%
\bibitem [{\citenamefont {Giannopoulou}\ \emph {et~al.}(2007)\citenamefont
  {Giannopoulou}, \citenamefont {Aletras}, \citenamefont {Pharmakakis},
  \citenamefont {Papatheodorou},\ and\ \citenamefont {Yannopoulos}}]{eye}%
  \BibitemOpen
  \bibfield  {author} {\bibinfo {author} {\bibfnamefont {A.}~\bibnamefont
  {Giannopoulou}}, \bibinfo {author} {\bibfnamefont {A.~J.}\ \bibnamefont
  {Aletras}}, \bibinfo {author} {\bibfnamefont {N.}~\bibnamefont
  {Pharmakakis}}, \bibinfo {author} {\bibfnamefont {G.}~\bibnamefont
  {Papatheodorou}},\ and\ \bibinfo {author} {\bibfnamefont {S.~N.}\
  \bibnamefont {Yannopoulos}},\ }\bibfield  {title} {\bibinfo {title} {Dynamics
  of proteins: Light scattering study of dilute and dense colloidal suspensions
  of eye lens homogenates},\ }\href {https://doi.org/10.1063/1.2798758}
  {\bibfield  {journal} {\bibinfo  {journal} {J. Chem. Phys.}\ }\textbf
  {\bibinfo {volume} {127}},\ \bibinfo {pages} {205101} (\bibinfo {year}
  {2007})}\BibitemShut {NoStop}%
\bibitem [{\citenamefont {Onsager}(1931)}]{onsager1931}%
  \BibitemOpen
  \bibfield  {author} {\bibinfo {author} {\bibfnamefont {L.}~\bibnamefont
  {Onsager}},\ }\bibfield  {title} {\bibinfo {title} {Reciprocal relations in
  irreversible processes. {II}.},\ }\href
  {https://doi.org/10.1103/PhysRev.38.2265} {\bibfield  {journal} {\bibinfo
  {journal} {Phys. Rev.}\ }\textbf {\bibinfo {volume} {38}},\ \bibinfo {pages}
  {2265} (\bibinfo {year} {1931})}\BibitemShut {NoStop}%
\bibitem [{\citenamefont {Wilson}\ \emph {et~al.}(2021)\citenamefont {Wilson},
  \citenamefont {Woodhouse}, \citenamefont {Simpson},\ and\ \citenamefont
  {Baker}}]{wilson2021}%
  \BibitemOpen
  \bibfield  {author} {\bibinfo {author} {\bibfnamefont {D.~B.}\ \bibnamefont
  {Wilson}}, \bibinfo {author} {\bibfnamefont {F.~G.}\ \bibnamefont
  {Woodhouse}}, \bibinfo {author} {\bibfnamefont {M.~J.}\ \bibnamefont
  {Simpson}},\ and\ \bibinfo {author} {\bibfnamefont {R.~E.}\ \bibnamefont
  {Baker}},\ }\bibfield  {title} {\bibinfo {title} {Crowded transport within
  networked representations of complex geometries},\ }\href
  {https://doi.org/10.1038/s42005-021-00732-y} {\bibfield  {journal} {\bibinfo
  {journal} {Commun. Phys.}\ }\textbf {\bibinfo {volume} {4}},\ \bibinfo
  {pages} {232} (\bibinfo {year} {2021})}\BibitemShut {NoStop}%
\bibitem [{\citenamefont {de~Moura}(2005)}]{demoura2005}%
  \BibitemOpen
  \bibfield  {author} {\bibinfo {author} {\bibfnamefont {A.~P.~S.}\
  \bibnamefont {de~Moura}},\ }\bibfield  {title} {\bibinfo {title}
  {{Fermi-Dirac statistics and traffic in complex networks}},\ }\href
  {https://doi.org/10.1103/PhysRevE.71.066114} {\bibfield  {journal} {\bibinfo
  {journal} {Phys. Rev. E}\ }\textbf {\bibinfo {volume} {71}},\ \bibinfo
  {pages} {066114} (\bibinfo {year} {2005})}\BibitemShut {NoStop}%
\bibitem [{\citenamefont {{De Martino}}\ \emph {et~al.}(2009)\citenamefont {{De
  Martino}}, \citenamefont {Dall'Asta}, \citenamefont {Bianconi},\ and\
  \citenamefont {Marsili}}]{demartino2009congestion}%
  \BibitemOpen
  \bibfield  {author} {\bibinfo {author} {\bibfnamefont {D.}~\bibnamefont {{De
  Martino}}}, \bibinfo {author} {\bibfnamefont {L.}~\bibnamefont {Dall'Asta}},
  \bibinfo {author} {\bibfnamefont {G.}~\bibnamefont {Bianconi}},\ and\
  \bibinfo {author} {\bibfnamefont {M.}~\bibnamefont {Marsili}},\ }\bibfield
  {title} {\bibinfo {title} {{Congestion phenomena on complex networks}},\
  }\href {https://doi.org/10.1103/PhysRevE.79.015101} {\bibfield  {journal}
  {\bibinfo  {journal} {Physical Review E}\ }\textbf {\bibinfo {volume} {79}},\
  \bibinfo {pages} {015101} (\bibinfo {year} {2009})}\BibitemShut {NoStop}%
\bibitem [{\citenamefont {Rooney}\ \emph {et~al.}(2006)\citenamefont {Rooney},
  \citenamefont {McCann}, \citenamefont {Gellner},\ and\ \citenamefont
  {Moore}}]{rooney2006}%
  \BibitemOpen
  \bibfield  {author} {\bibinfo {author} {\bibfnamefont {N.}~\bibnamefont
  {Rooney}}, \bibinfo {author} {\bibfnamefont {K.}~\bibnamefont {McCann}},
  \bibinfo {author} {\bibfnamefont {G.}~\bibnamefont {Gellner}},\ and\ \bibinfo
  {author} {\bibfnamefont {J.~C.}\ \bibnamefont {Moore}},\ }\bibfield  {title}
  {\bibinfo {title} {Structural asymmetry and the stability of diverse food
  webs},\ }\href {https://doi.org/10.1038/nature04887} {\bibfield  {journal}
  {\bibinfo  {journal} {Nature}\ }\textbf {\bibinfo {volume} {442}},\ \bibinfo
  {pages} {265} (\bibinfo {year} {2006})}\BibitemShut {NoStop}%
\bibitem [{\citenamefont {Arnoldi}\ \emph {et~al.}(2018)\citenamefont
  {Arnoldi}, \citenamefont {Bideault}, \citenamefont {Loreau},\ and\
  \citenamefont {Haegeman}}]{arnoldi2018}%
  \BibitemOpen
  \bibfield  {author} {\bibinfo {author} {\bibfnamefont {J.-F.}\ \bibnamefont
  {Arnoldi}}, \bibinfo {author} {\bibfnamefont {A.}~\bibnamefont {Bideault}},
  \bibinfo {author} {\bibfnamefont {M.}~\bibnamefont {Loreau}},\ and\ \bibinfo
  {author} {\bibfnamefont {B.}~\bibnamefont {Haegeman}},\ }\bibfield  {title}
  {\bibinfo {title} {How ecosystems recover from pulse perturbations: A theory
  of short- to long-term responses},\ }\href
  {https://doi.org/10.1016/j.jtbi.2017.10.003} {\bibfield  {journal} {\bibinfo
  {journal} {J. Theor. Biol.}\ }\textbf {\bibinfo {volume} {436}},\ \bibinfo
  {pages} {79} (\bibinfo {year} {2018})}\BibitemShut {NoStop}%
\bibitem [{\citenamefont {Asllani}\ \emph {et~al.}(2018)\citenamefont
  {Asllani}, \citenamefont {Carletti}, \citenamefont {{Di Patti}},
  \citenamefont {Fanelli},\ and\ \citenamefont
  {Piazza}}]{PhysRevLett.120.158301}%
  \BibitemOpen
  \bibfield  {author} {\bibinfo {author} {\bibfnamefont {M.}~\bibnamefont
  {Asllani}}, \bibinfo {author} {\bibfnamefont {T.}~\bibnamefont {Carletti}},
  \bibinfo {author} {\bibfnamefont {F.}~\bibnamefont {{Di Patti}}}, \bibinfo
  {author} {\bibfnamefont {D.}~\bibnamefont {Fanelli}},\ and\ \bibinfo {author}
  {\bibfnamefont {F.}~\bibnamefont {Piazza}},\ }\bibfield  {title} {\bibinfo
  {title} {{Hopping in the crowd to unveil network topology}},\ }\href
  {https://doi.org/10.1103/PhysRevLett.120.158301} {\bibfield  {journal}
  {\bibinfo  {journal} {Physical Review Letters}\ }\textbf {\bibinfo {volume}
  {120}},\ \bibinfo {pages} {158301} (\bibinfo {year} {2018})}\BibitemShut
  {NoStop}%
\bibitem [{\citenamefont {Carletti}\ \emph {et~al.}(2020)\citenamefont
  {Carletti}, \citenamefont {Asllani}, \citenamefont {Fanelli},\ and\
  \citenamefont {Latora}}]{carletti2020nonlinear}%
  \BibitemOpen
  \bibfield  {author} {\bibinfo {author} {\bibfnamefont {T.}~\bibnamefont
  {Carletti}}, \bibinfo {author} {\bibfnamefont {M.}~\bibnamefont {Asllani}},
  \bibinfo {author} {\bibfnamefont {D.}~\bibnamefont {Fanelli}},\ and\ \bibinfo
  {author} {\bibfnamefont {V.}~\bibnamefont {Latora}},\ }\bibfield  {title}
  {\bibinfo {title} {{Nonlinear walkers and efficient exploration of congested
  networks}},\ }\href {https://doi.org/10.1103/PhysRevResearch.2.033012}
  {\bibfield  {journal} {\bibinfo  {journal} {Physical Review Research}\
  }\textbf {\bibinfo {volume} {2}},\ \bibinfo {pages} {033012} (\bibinfo {year}
  {2020})}\BibitemShut {NoStop}%
\bibitem [{\citenamefont {de~Kemmeter}\ and\ \citenamefont
  {Carletti}(2024)}]{dekemmeter2024multi}%
  \BibitemOpen
  \bibfield  {author} {\bibinfo {author} {\bibfnamefont {J.-F.}\ \bibnamefont
  {de~Kemmeter}}\ and\ \bibinfo {author} {\bibfnamefont {T.}~\bibnamefont
  {Carletti}},\ }\bibfield  {title} {\bibinfo {title} {{Multigraph
  reconstruction via nonlinear random walk}},\ }\href
  {https://doi.org/10.1093/comnet/cnae038} {\bibfield  {journal} {\bibinfo
  {journal} {J. Complex Netw.}\ }\textbf {\bibinfo {volume} {12}},\ \bibinfo
  {pages} {cnae038} (\bibinfo {year} {2024})}\BibitemShut {NoStop}%
\bibitem [{\citenamefont {Siebert}\ \emph {et~al.}(2022)\citenamefont
  {Siebert}, \citenamefont {Gleeson},\ and\ \citenamefont
  {Asllani}}]{siebert2022nonlinear}%
  \BibitemOpen
  \bibfield  {author} {\bibinfo {author} {\bibfnamefont {B.~A.}\ \bibnamefont
  {Siebert}}, \bibinfo {author} {\bibfnamefont {J.~P.}\ \bibnamefont
  {Gleeson}},\ and\ \bibinfo {author} {\bibfnamefont {M.}~\bibnamefont
  {Asllani}},\ }\bibfield  {title} {\bibinfo {title} {{Nonlinear random walks
  optimize the trade-off between cost and prevention in epidemics lockdown
  measures: The ESIR model}},\ }\href
  {https://doi.org/10.1016/j.chaos.2022.112322} {\bibfield  {journal} {\bibinfo
   {journal} {Chaos, Solitons \& Fractals}\ }\textbf {\bibinfo {volume}
  {161}},\ \bibinfo {pages} {112322} (\bibinfo {year} {2022})}\BibitemShut
  {NoStop}%
\bibitem [{\citenamefont {de~Kemmeter}\ \emph {et~al.}(2022)\citenamefont
  {de~Kemmeter}, \citenamefont {Carletti},\ and\ \citenamefont
  {Asllani}}]{de2022self}%
  \BibitemOpen
  \bibfield  {author} {\bibinfo {author} {\bibfnamefont {J.-F.}\ \bibnamefont
  {de~Kemmeter}}, \bibinfo {author} {\bibfnamefont {T.}~\bibnamefont
  {Carletti}},\ and\ \bibinfo {author} {\bibfnamefont {M.}~\bibnamefont
  {Asllani}},\ }\bibfield  {title} {\bibinfo {title} {{Self-segregation in
  heterogeneous metapopulation landscapes}},\ }\href
  {https://doi.org/10.1016/j.jtbi.2022.111271} {\bibfield  {journal} {\bibinfo
  {journal} {Journal of Theoretical Biology}\ }\textbf {\bibinfo {volume}
  {554}},\ \bibinfo {pages} {111271} (\bibinfo {year} {2022})}\BibitemShut
  {NoStop}%
\bibitem [{\citenamefont {de~Kemmeter}\ \emph {et~al.}(2024)\citenamefont
  {de~Kemmeter}, \citenamefont {Byrne}, \citenamefont {Dunne}, \citenamefont
  {Carletti},\ and\ \citenamefont {Asllani}}]{de2024emergence}%
  \BibitemOpen
  \bibfield  {author} {\bibinfo {author} {\bibfnamefont {J.-F.}\ \bibnamefont
  {de~Kemmeter}}, \bibinfo {author} {\bibfnamefont {A.}~\bibnamefont {Byrne}},
  \bibinfo {author} {\bibfnamefont {A.}~\bibnamefont {Dunne}}, \bibinfo
  {author} {\bibfnamefont {T.}~\bibnamefont {Carletti}},\ and\ \bibinfo
  {author} {\bibfnamefont {M.}~\bibnamefont {Asllani}},\ }\bibfield  {title}
  {\bibinfo {title} {{Emergence of power-law distributions in self-segregation
  reaction-diffusion processes}},\ }\href
  {https://doi.org/10.1103/PhysRevE.110.L012201} {\bibfield  {journal}
  {\bibinfo  {journal} {Physical Review E}\ }\textbf {\bibinfo {volume}
  {110}},\ \bibinfo {pages} {L012201} (\bibinfo {year} {2024})}\BibitemShut
  {NoStop}%
\bibitem [{\citenamefont {Orgeron}\ and\ \citenamefont
  {Asllani}(2026)}]{orgeron2025habitat}%
  \BibitemOpen
  \bibfield  {author} {\bibinfo {author} {\bibfnamefont {J.~A.}\ \bibnamefont
  {Orgeron}}\ and\ \bibinfo {author} {\bibfnamefont {M.}~\bibnamefont
  {Asllani}},\ }\bibfield  {title} {\bibinfo {title} {{Habitat fragmentation
  promotes spatial scale separation under resource competition}},\ }\href
  {https://doi.org/10.1016/j.jtbi.2025.112367} {\bibfield  {journal} {\bibinfo
  {journal} {Journal of Theoretical Biology}\ }\textbf {\bibinfo {volume}
  {621}},\ \bibinfo {pages} {112367} (\bibinfo {year} {2026})}\BibitemShut
  {NoStop}%
\bibitem [{\citenamefont {Liggett}(1999)}]{liggett1999stochastic}%
  \BibitemOpen
  \bibfield  {author} {\bibinfo {author} {\bibfnamefont {T.~M.}\ \bibnamefont
  {Liggett}},\ }\href {https://doi.org/10.1007/978-3-662-03990-8} {\emph
  {\bibinfo {title} {{Stochastic Interacting Systems: Contact, Voter and
  Exclusion Processes}}}}\ (\bibinfo  {publisher} {Springer},\ \bibinfo {year}
  {1999})\BibitemShut {NoStop}%
\bibitem [{\citenamefont {Fanelli}\ and\ \citenamefont
  {McKane}(2010)}]{fanelli2010diffusion}%
  \BibitemOpen
  \bibfield  {author} {\bibinfo {author} {\bibfnamefont {D.}~\bibnamefont
  {Fanelli}}\ and\ \bibinfo {author} {\bibfnamefont {A.~J.}\ \bibnamefont
  {McKane}},\ }\bibfield  {title} {\bibinfo {title} {{Diffusion in a crowded
  environment}},\ }\href {https://doi.org/10.1103/PhysRevE.82.021113}
  {\bibfield  {journal} {\bibinfo  {journal} {Physical Review E}\ }\textbf
  {\bibinfo {volume} {82}},\ \bibinfo {pages} {021113} (\bibinfo {year}
  {2010})}\BibitemShut {NoStop}%
\bibitem [{\citenamefont {Sch\"utz}\ and\ \citenamefont
  {Sandow}(1994)}]{schutz1994}%
  \BibitemOpen
  \bibfield  {author} {\bibinfo {author} {\bibfnamefont {G.}~\bibnamefont
  {Sch\"utz}}\ and\ \bibinfo {author} {\bibfnamefont {S.}~\bibnamefont
  {Sandow}},\ }\bibfield  {title} {\bibinfo {title} {{Non-Abelian symmetries of
  stochastic processes: Derivation of correlation functions for random-vertex
  models and disordered-interacting-particle systems}},\ }\href
  {https://doi.org/10.1103/PhysRevE.49.2726} {\bibfield  {journal} {\bibinfo
  {journal} {Phys. Rev. E}\ }\textbf {\bibinfo {volume} {49}},\ \bibinfo
  {pages} {2726} (\bibinfo {year} {1994})}\BibitemShut {NoStop}%
\bibitem [{\citenamefont {Giardin\`a}\ \emph {et~al.}(2009)\citenamefont
  {Giardin\`a}, \citenamefont {Kurchan}, \citenamefont {Redig},\ and\
  \citenamefont {Vafayi}}]{giardina2009}%
  \BibitemOpen
  \bibfield  {author} {\bibinfo {author} {\bibfnamefont {C.}~\bibnamefont
  {Giardin\`a}}, \bibinfo {author} {\bibfnamefont {J.}~\bibnamefont {Kurchan}},
  \bibinfo {author} {\bibfnamefont {F.}~\bibnamefont {Redig}},\ and\ \bibinfo
  {author} {\bibfnamefont {K.}~\bibnamefont {Vafayi}},\ }\bibfield  {title}
  {\bibinfo {title} {{Duality and hidden symmetries in interacting particle
  systems}},\ }\href {https://doi.org/10.1007/s10955-009-9716-2} {\bibfield
  {journal} {\bibinfo  {journal} {J. Stat. Phys.}\ }\textbf {\bibinfo {volume}
  {135}},\ \bibinfo {pages} {25} (\bibinfo {year} {2009})},\ \bibinfo {note}
  {{Sec.~4}}\BibitemShut {NoStop}%
\bibitem [{\citenamefont {Galanti}\ \emph {et~al.}(2016)\citenamefont
  {Galanti}, \citenamefont {Fanelli},\ and\ \citenamefont
  {Piazza}}]{galanti2016}%
  \BibitemOpen
  \bibfield  {author} {\bibinfo {author} {\bibfnamefont {M.}~\bibnamefont
  {Galanti}}, \bibinfo {author} {\bibfnamefont {D.}~\bibnamefont {Fanelli}},\
  and\ \bibinfo {author} {\bibfnamefont {F.}~\bibnamefont {Piazza}},\
  }\bibfield  {title} {\bibinfo {title} {{Macroscopic transport equations in
  many-body systems from microscopic exclusion processes in disordered media: A
  review}},\ }\href {https://doi.org/10.3389/fphy.2016.00033} {\bibfield
  {journal} {\bibinfo  {journal} {Front. Phys.}\ }\textbf {\bibinfo {volume}
  {4}},\ \bibinfo {pages} {33} (\bibinfo {year} {2016})}\BibitemShut {NoStop}%
\bibitem [{\citenamefont {McGraw}\ and\ \citenamefont
  {Menzinger}(2008)}]{mcgraw2008}%
  \BibitemOpen
  \bibfield  {author} {\bibinfo {author} {\bibfnamefont {P.~N.}\ \bibnamefont
  {McGraw}}\ and\ \bibinfo {author} {\bibfnamefont {M.}~\bibnamefont
  {Menzinger}},\ }\bibfield  {title} {\bibinfo {title} {{Laplacian spectra as a
  diagnostic tool for network structure and dynamics}},\ }\href
  {https://doi.org/10.1103/PhysRevE.77.031102} {\bibfield  {journal} {\bibinfo
  {journal} {Physical Review E}\ }\textbf {\bibinfo {volume} {77}},\ \bibinfo
  {pages} {031102} (\bibinfo {year} {2008})}\BibitemShut {NoStop}%
\bibitem [{\citenamefont {Hata}\ and\ \citenamefont {Nakao}(2017)}]{hata2017}%
  \BibitemOpen
  \bibfield  {author} {\bibinfo {author} {\bibfnamefont {S.}~\bibnamefont
  {Hata}}\ and\ \bibinfo {author} {\bibfnamefont {H.}~\bibnamefont {Nakao}},\
  }\bibfield  {title} {\bibinfo {title} {{Localization of Laplacian
  eigenvectors on random networks}},\ }\href
  {https://doi.org/10.1038/s41598-017-01010-0} {\bibfield  {journal} {\bibinfo
  {journal} {Scientific Reports}\ }\textbf {\bibinfo {volume} {7}},\ \bibinfo
  {pages} {1121} (\bibinfo {year} {2017})}\BibitemShut {NoStop}%
\bibitem [{\citenamefont {Pastor-Satorras}\ and\ \citenamefont
  {Castellano}(2016)}]{pastor2016}%
  \BibitemOpen
  \bibfield  {author} {\bibinfo {author} {\bibfnamefont {R.}~\bibnamefont
  {Pastor-Satorras}}\ and\ \bibinfo {author} {\bibfnamefont {C.}~\bibnamefont
  {Castellano}},\ }\bibfield  {title} {\bibinfo {title} {{Distinct types of
  eigenvector localization in networks}},\ }\href
  {https://doi.org/10.1038/srep18847} {\bibfield  {journal} {\bibinfo
  {journal} {Scientific Reports}\ }\textbf {\bibinfo {volume} {6}},\ \bibinfo
  {pages} {18847} (\bibinfo {year} {2016})}\BibitemShut {NoStop}%
\bibitem [{\citenamefont {Qian}\ \emph {et~al.}(2026)\citenamefont {Qian},
  \citenamefont {Casiday}, \citenamefont {Hood},\ and\ \citenamefont
  {Asllani}}]{qian2026complexity}%
  \BibitemOpen
  \bibfield  {author} {\bibinfo {author} {\bibfnamefont {H.}~\bibnamefont
  {Qian}}, \bibinfo {author} {\bibfnamefont {B.}~\bibnamefont {Casiday}},
  \bibinfo {author} {\bibfnamefont {G.}~\bibnamefont {Hood}},\ and\ \bibinfo
  {author} {\bibfnamefont {M.}~\bibnamefont {Asllani}},\ }\href@noop {}
  {\bibinfo {title} {{Complexity Reveals the Microscopic Origins of Macroscopic
  Dynamics}}} (\bibinfo {year} {2026}),\ \Eprint
  {https://arxiv.org/abs/2606.01735} {arXiv:2606.01735} \BibitemShut {NoStop}%
\bibitem [{\citenamefont {Masuda}\ \emph {et~al.}(2017)\citenamefont {Masuda},
  \citenamefont {Porter},\ and\ \citenamefont {Lambiotte}}]{masuda2017random}%
  \BibitemOpen
  \bibfield  {author} {\bibinfo {author} {\bibfnamefont {N.}~\bibnamefont
  {Masuda}}, \bibinfo {author} {\bibfnamefont {M.~A.}\ \bibnamefont {Porter}},\
  and\ \bibinfo {author} {\bibfnamefont {R.}~\bibnamefont {Lambiotte}},\
  }\bibfield  {title} {\bibinfo {title} {{Random walks and diffusion on
  networks}},\ }\href {https://doi.org/10.1016/j.physrep.2017.07.007}
  {\bibfield  {journal} {\bibinfo  {journal} {Physics Reports}\ }\textbf
  {\bibinfo {volume} {716--717}},\ \bibinfo {pages} {1} (\bibinfo {year}
  {2017})}\BibitemShut {NoStop}%
\bibitem [{\citenamefont {Biswal}\ and\ \citenamefont
  {Lanchier}(2023)}]{biswal2023}%
  \BibitemOpen
  \bibfield  {author} {\bibinfo {author} {\bibfnamefont {S.}~\bibnamefont
  {Biswal}}\ and\ \bibinfo {author} {\bibfnamefont {N.}~\bibnamefont
  {Lanchier}},\ }\bibfield  {title} {\bibinfo {title} {{Monotonicity result for
  the simple exclusion process on finite connected graphs}},\ }\href
  {https://doi.org/10.30757/ALEA.v20-02} {\bibfield  {journal} {\bibinfo
  {journal} {ALEA Lat. Am. J. Probab. Math. Stat.}\ }\textbf {\bibinfo {volume}
  {20}},\ \bibinfo {pages} {21} (\bibinfo {year} {2023})}\BibitemShut {NoStop}%
\bibitem [{\citenamefont {Kurtz}(1970)}]{kurtz1970}%
  \BibitemOpen
  \bibfield  {author} {\bibinfo {author} {\bibfnamefont {T.~G.}\ \bibnamefont
  {Kurtz}},\ }\bibfield  {title} {\bibinfo {title} {{Solutions of ordinary
  differential equations as limits of pure jump Markov processes}},\ }\href
  {https://doi.org/10.2307/3212147} {\bibfield  {journal} {\bibinfo  {journal}
  {J. Appl. Probab.}\ }\textbf {\bibinfo {volume} {7}},\ \bibinfo {pages} {49}
  (\bibinfo {year} {1970})}\BibitemShut {NoStop}%
\bibitem [{Note1()}]{Note1}%
  \BibitemOpen
  \bibinfo {note} {In the edge-centric walk, both directions have the same
  attempt rate \(W_{ij}\)~\cite {masuda2017random,biswal2023}, so the exclusion
  terms cancel on each edge.}\BibitemShut {Stop}%
\bibitem [{\citenamefont {Flandreau}\ and\ \citenamefont
  {Jobst}(2005)}]{flandreauJobst}%
  \BibitemOpen
  \bibfield  {author} {\bibinfo {author} {\bibfnamefont {M.}~\bibnamefont
  {Flandreau}}\ and\ \bibinfo {author} {\bibfnamefont {C.}~\bibnamefont
  {Jobst}},\ }\bibfield  {title} {\bibinfo {title} {{The ties that divide: A
  network analysis of the international monetary system, 1890--1910}},\ }\href
  {https://doi.org/10.1017/S0022050705000379} {\bibfield  {journal} {\bibinfo
  {journal} {J. Econ. Hist.}\ }\textbf {\bibinfo {volume} {65}},\ \bibinfo
  {pages} {977} (\bibinfo {year} {2005})}\BibitemShut {NoStop}%
\bibitem [{\citenamefont {Levin}\ \emph {et~al.}(2009)\citenamefont {Levin},
  \citenamefont {Peres},\ and\ \citenamefont {Wilmer}}]{lpw}%
  \BibitemOpen
  \bibfield  {author} {\bibinfo {author} {\bibfnamefont {D.~A.}\ \bibnamefont
  {Levin}}, \bibinfo {author} {\bibfnamefont {Y.}~\bibnamefont {Peres}},\ and\
  \bibinfo {author} {\bibfnamefont {E.~L.}\ \bibnamefont {Wilmer}},\ }\href
  {https://doi.org/10.1090/mbk/058} {\emph {\bibinfo {title} {{Markov Chains
  and Mixing Times}}}}\ (\bibinfo  {publisher} {American Mathematical
  Society},\ \bibinfo {address} {Providence, RI},\ \bibinfo {year} {2009})\
  \bibinfo {note} {{Sec.~4.2, Eq.~(4.13)}}\BibitemShut {NoStop}%
\bibitem [{\citenamefont {Avena-Koenigsberger}\ \emph
  {et~al.}(2018)\citenamefont {Avena-Koenigsberger}, \citenamefont {Misic},\
  and\ \citenamefont {Sporns}}]{avena2018communication}%
  \BibitemOpen
  \bibfield  {author} {\bibinfo {author} {\bibfnamefont {A.}~\bibnamefont
  {Avena-Koenigsberger}}, \bibinfo {author} {\bibfnamefont {B.}~\bibnamefont
  {Misic}},\ and\ \bibinfo {author} {\bibfnamefont {O.}~\bibnamefont
  {Sporns}},\ }\bibfield  {title} {\bibinfo {title} {{Communication dynamics in
  complex brain networks}},\ }\href {https://doi.org/10.1038/nrn.2017.149}
  {\bibfield  {journal} {\bibinfo  {journal} {Nature Reviews Neuroscience}\
  }\textbf {\bibinfo {volume} {19}},\ \bibinfo {pages} {17} (\bibinfo {year}
  {2018})}\BibitemShut {NoStop}%
\bibitem [{\citenamefont {Mihalcea}\ and\ \citenamefont
  {Tarau}(2004)}]{mihalcea2004textrank}%
  \BibitemOpen
  \bibfield  {author} {\bibinfo {author} {\bibfnamefont {R.}~\bibnamefont
  {Mihalcea}}\ and\ \bibinfo {author} {\bibfnamefont {P.}~\bibnamefont
  {Tarau}},\ }\bibfield  {title} {\bibinfo {title} {{TextRank: Bringing Order
  into Text}},\ }in\ \href {https://aclanthology.org/W04-3252/} {\emph
  {\bibinfo {booktitle} {Proceedings of the 2004 Conference on Empirical
  Methods in Natural Language Processing}}}\ (\bibinfo {year} {2004})\ pp.\
  \bibinfo {pages} {404--411}\BibitemShut {NoStop}%
\bibitem [{\citenamefont {Kunegis}(2016)}]{Kunegis2016}%
  \BibitemOpen
  \bibfield  {author} {\bibinfo {author} {\bibfnamefont {J.}~\bibnamefont
  {Kunegis}},\ }\href {https://networks.skewed.de/net/dnc} {\bibinfo {title}
  {{DNC emails co-recipients}}},\ \bibinfo {howpublished} {{KONECT, the Koblenz
  Network Collection}} (\bibinfo {year} {2016})\BibitemShut {NoStop}%
\bibitem [{\citenamefont {{Transportation Networks for Research Core
  Team}}(2026)}]{TransportationNetworks}%
  \BibitemOpen
  \bibfield  {author} {\bibinfo {author} {\bibnamefont {{Transportation
  Networks for Research Core Team}}},\ }\href
  {https://github.com/bstabler/TransportationNetworks} {\bibinfo {title}
  {{Transportation Networks for Research}}} (\bibinfo {year} {2026}),\ \bibinfo
  {note} {{accessed 3 August 2026}}\BibitemShut {NoStop}%
\bibitem [{\citenamefont {Dunne}\ \emph {et~al.}(2013)\citenamefont {Dunne},
  \citenamefont {Lafferty}, \citenamefont {Dobson} \emph {et~al.}}]{Dunne2013}%
  \BibitemOpen
  \bibfield  {author} {\bibinfo {author} {\bibfnamefont {J.~A.}\ \bibnamefont
  {Dunne}}, \bibinfo {author} {\bibfnamefont {K.~D.}\ \bibnamefont {Lafferty}},
  \bibinfo {author} {\bibfnamefont {A.~P.}\ \bibnamefont {Dobson}}, \emph
  {et~al.},\ }\bibfield  {title} {\bibinfo {title} {{Parasites affect food web
  structure primarily through increased diversity and complexity}},\ }\href
  {https://doi.org/10.1371/journal.pbio.1001579} {\bibfield  {journal}
  {\bibinfo  {journal} {PLoS Biology}\ }\textbf {\bibinfo {volume} {11}},\
  \bibinfo {pages} {e1001579} (\bibinfo {year} {2013})}\BibitemShut {NoStop}%
\bibitem [{\citenamefont {Ekl{\"o}f}\ \emph {et~al.}(2013)\citenamefont
  {Ekl{\"o}f}, \citenamefont {Jacob}, \citenamefont {Kopp} \emph
  {et~al.}}]{Eklof2013}%
  \BibitemOpen
  \bibfield  {author} {\bibinfo {author} {\bibfnamefont {A.}~\bibnamefont
  {Ekl{\"o}f}}, \bibinfo {author} {\bibfnamefont {U.}~\bibnamefont {Jacob}},
  \bibinfo {author} {\bibfnamefont {J.}~\bibnamefont {Kopp}}, \emph {et~al.},\
  }\bibfield  {title} {\bibinfo {title} {{The dimensionality of ecological
  networks}},\ }\href {https://doi.org/10.1111/ele.12081} {\bibfield  {journal}
  {\bibinfo  {journal} {Ecology Letters}\ }\textbf {\bibinfo {volume} {16}},\
  \bibinfo {pages} {577} (\bibinfo {year} {2013})}\BibitemShut {NoStop}%
\bibitem [{\citenamefont {Hattori}\ \emph {et~al.}(2007)\citenamefont
  {Hattori}, \citenamefont {Ushiki}, \citenamefont {Courbin},\ and\
  \citenamefont {Panizza}}]{hattori}%
  \BibitemOpen
  \bibfield  {author} {\bibinfo {author} {\bibfnamefont {Y.}~\bibnamefont
  {Hattori}}, \bibinfo {author} {\bibfnamefont {H.}~\bibnamefont {Ushiki}},
  \bibinfo {author} {\bibfnamefont {L.}~\bibnamefont {Courbin}},\ and\ \bibinfo
  {author} {\bibfnamefont {P.}~\bibnamefont {Panizza}},\ }\bibfield  {title}
  {\bibinfo {title} {Slow relaxation mode in concentrated oil-in-water
  microemulsions consisting of repulsive droplets},\ }\href
  {https://doi.org/10.1103/PhysRevE.75.021504} {\bibfield  {journal} {\bibinfo
  {journal} {Phys. Rev. E}\ }\textbf {\bibinfo {volume} {75}},\ \bibinfo
  {pages} {021504} (\bibinfo {year} {2007})}\BibitemShut {NoStop}%
\bibitem [{\citenamefont {Szederk{\'e}nyi}\ \emph {et~al.}(2022)\citenamefont
  {Szederk{\'e}nyi}, \citenamefont {{\'A}cs}, \citenamefont {Lipt{\'a}k},\ and\
  \citenamefont {V{\'a}ghy}}]{szederkenyi}%
  \BibitemOpen
  \bibfield  {author} {\bibinfo {author} {\bibfnamefont {G.}~\bibnamefont
  {Szederk{\'e}nyi}}, \bibinfo {author} {\bibfnamefont {B.}~\bibnamefont
  {{\'A}cs}}, \bibinfo {author} {\bibfnamefont {G.}~\bibnamefont
  {Lipt{\'a}k}},\ and\ \bibinfo {author} {\bibfnamefont {M.~A.}\ \bibnamefont
  {V{\'a}ghy}},\ }\bibfield  {title} {\bibinfo {title} {{Persistence and
  stability of a class of kinetic compartmental models}},\ }\href
  {https://doi.org/10.1007/s10910-022-01338-7} {\bibfield  {journal} {\bibinfo
  {journal} {J. Math. Chem.}\ }\textbf {\bibinfo {volume} {60}},\ \bibinfo
  {pages} {1001} (\bibinfo {year} {2022})},\ \bibinfo {note}
  {{Sec.~5}}\BibitemShut {NoStop}%
\bibitem [{\citenamefont {Bone}\ \emph {et~al.}(2022)\citenamefont {Bone},
  \citenamefont {Sharpe}, \citenamefont {Wales},\ and\ \citenamefont
  {Green}}]{bone}%
  \BibitemOpen
  \bibfield  {author} {\bibinfo {author} {\bibfnamefont {R.~A.}\ \bibnamefont
  {Bone}}, \bibinfo {author} {\bibfnamefont {D.~J.}\ \bibnamefont {Sharpe}},
  \bibinfo {author} {\bibfnamefont {D.~J.}\ \bibnamefont {Wales}},\ and\
  \bibinfo {author} {\bibfnamefont {J.~R.}\ \bibnamefont {Green}},\ }\bibfield
  {title} {\bibinfo {title} {{Stochastic paths controlling speed and
  dissipation}},\ }\href {https://doi.org/10.1103/PhysRevE.106.054151}
  {\bibfield  {journal} {\bibinfo  {journal} {Phys. Rev. E}\ }\textbf {\bibinfo
  {volume} {106}},\ \bibinfo {pages} {054151} (\bibinfo {year}
  {2022})}\BibitemShut {NoStop}%
\bibitem [{\citenamefont {Aldous}\ and\ \citenamefont
  {Fill}(2002)}]{aldousfill}%
  \BibitemOpen
  \bibfield  {author} {\bibinfo {author} {\bibfnamefont {D.}~\bibnamefont
  {Aldous}}\ and\ \bibinfo {author} {\bibfnamefont {J.~A.}\ \bibnamefont
  {Fill}},\ }\href@noop {} {\bibinfo {title} {{Reversible Markov Chains and
  Random Walks on Graphs}}} (\bibinfo {year} {2002}),\ \bibinfo {note}
  {{recompiled 2014,
  \href{https://www.stat.berkeley.edu/~aldous/RWG/Book_Ralph/Ch3.S5.html}{Sec.~3.5.1,
  proof of Lemma~3.17}}}\BibitemShut {NoStop}%
\end{thebibliography}
\end{document}